\documentclass[10pt,conference]{IEEEtran}
\IEEEoverridecommandlockouts

\usepackage{booktabs}
\usepackage{amsmath}
\usepackage{amssymb}
\usepackage{amsthm}
\usepackage{graphicx}
\usepackage{listings}
\usepackage{float}
\usepackage{multirow}
\usepackage{algorithm}
\usepackage[noend]{algpseudocode}
\usepackage{mathrsfs}
\usepackage{mathpartir}
\usepackage{dsfont} 
\usepackage{stmaryrd}
\usepackage{url}
\usepackage{textcomp} 
\usepackage{mathpartir} 
\usepackage{caption}
\usepackage{multicol}
\usepackage{blindtext}
\usepackage{alltt} 
\usepackage{bbm}
\usepackage{alltt}
\usepackage{verbdef}
\usepackage{xspace}
\usepackage{verbatim}
\usepackage[inline, shortlabels]{enumitem}
\usepackage{lipsum}
\usepackage{wrapfig}
\usepackage{xcolor}
\usepackage{hyperref}
\hypersetup{linkcolor=black,citecolor=black,urlcolor=RubineRed}

\usepackage{enumitem}
\usepackage{fancyvrb}
\usepackage{pifont}
\usepackage{enumitem}
\lstdefinelanguage{Verus}{
  morekeywords={spec,proof,fn,requires,ensures,forall,exists,
                let,pub,return,true,false,bool,int,u64,f64,
                struct,impl,use,self,Self},
  sensitive=true,
  morecomment=[l]{//},
  morecomment=[s]{/*}{*/},
  morestring=[b]",
}
\lstdefinestyle{verus}{
  language=Verus,
  basicstyle=\ttfamily\scriptsize,
  keywordstyle=\color[rgb]{0,0.45,0}\bfseries,
  commentstyle=\color{gray}\itshape,
  columns=fullflexible,
  keepspaces=true,
  breaklines=true,
  xleftmargin=2em,
  aboveskip=3pt,
  belowskip=3pt,
  numberstyle=\tiny\color{gray},
  numbers=left,
  stepnumber=1,
  numbersep=4pt,
  firstnumber=1,
  showstringspaces=false,
}
\usepackage{tcolorbox}
\usepackage{flushend}
\usepackage{threeparttable}
\usepackage{tabularx}
\usepackage{graphicx}
\usepackage{subcaption}
\usepackage{framed}
\usepackage{nicematrix}
\usepackage{cite}
\usepackage{mathtools}

\newcommand{\etc}{\emph{etc}\xspace}
\newcommand{\ie}{\emph{i.e.}\xspace}

\newcommand{\code}[1]{{\small\texttt{#1}}}

\newcommand{\tname}[1]{\textsc{#1}\xspace}
\newcommand{\tool}{\tname{SReOrg}}

\newcommand{\dataold}{35,253\xspace}
\newcommand{\datatotal}{32,407\xspace}
\newcommand{\datatotalverus}{29,494\xspace}
\newcommand{\datatotaldafny}{2,913\xspace}
\newtheorem{theorem}{Theorem}

\newtheorem{definition}{Definition}

\setlist[itemize]{leftmargin=*}
\setlist[enumerate]{leftmargin=*}
\setlist{nosep}

\algrenewcommand\algorithmicrequire{\textbf{Input:}}
\algrenewcommand\algorithmicensure{\textbf{Output:}}

\begin{document}

\title{\tool : Refinement-Aware Program Specification Reorganization}

\author{
\IEEEauthorblockN{
Yuxi Ling\IEEEauthorrefmark{1},
Yufan Cai\IEEEauthorrefmark{1}\IEEEauthorrefmark{4}
Yuwei Liu\IEEEauthorrefmark{2},
Xinyi Wan\IEEEauthorrefmark{2},
Lin Huang\IEEEauthorrefmark{2},
Minghua Wang\IEEEauthorrefmark{2},
Naipeng Dong\IEEEauthorrefmark{3},
Jin Song Dong\IEEEauthorrefmark{1}
}
\IEEEauthorblockA{
\IEEEauthorrefmark{1}National University of Singapore
\IEEEauthorrefmark{2}Ant Group
\IEEEauthorrefmark{3}The University of Queensland
\\
\texttt{\{yuxiling,cai\_yufan\}@u.nus.edu}
\\
\texttt{\{lyw458372,wanxinyi.wxy,linyu.hl,minghua.wmh\}@antgroup.com}
\\
\texttt{n.dong@uq.edu.au};\texttt{dcsdjs@nus.edu.sg}
}
\thanks{\IEEEauthorrefmark{4}Corresponding author. Part of this work was conducted at Ant Group.}
}

\maketitle

\begin{abstract}
    Formal verification serves as a correctness oracle in many LLM-assisted code generation pipelines.
However, its guarantees are only as reliable as the formal specifications they check against. 
While LLMs can generate specifications at large scale, the resulting specifications are often redundant, inconsistent, incomplete, and structurally disorganized, shifting the bottleneck from specification generation to specification validation and organization.
In this paper, we present \tool, a refinement-aware framework for reorganizing Hoare-style specifications, grounded in lattice theory. 
\tool treats specifications as logical objects ordered by refinement, constructs specification orders, removes semantically redundant specifications, and identifies reuse opportunities where one implementation or proof can discharge multiple related specifications. 
When an expected domain structure is available, discrepancies between expected and recovered refinement relations can flag potential specification defects.
We evaluate \tool on \datatotal Verus and Dafny specifications from three public benchmarks.
\tool identifies about 15\% redundant specifications and 961 specification orders.
In the code-generation task, refinement-guided reuse achieves an average 20.94\% task-reuse rate.

\end{abstract}

\section{Introduction}
Large language models (LLMs) are changing how software is built. 
A common emerging practice, often called \emph{vibe coding}~\cite{vibecodingCHI,sarkar2025vibecodingprogrammingconversation,sapkota2025vibecodingvsagentic}, is to describe a program's intended behavior in natural language and let an LLM generate an implementation directly. 
However, the resulting code may appear plausible while silently violating unstated assumptions or satisfying only an approximate interpretation of the user's intent~\cite{tambon2025bugs,zhao2026vibecodingsafebenchmarking}.
For safety-critical and correctness-sensitive software, this motivates a shift from vibe coding to \emph{Specification-Driven Development}~\cite{fowler2025sdd,github2025speckit} (SDD). 
The intended behavior is first expressed as preconditions, postconditions, invariants, and auxiliary predicates. 
Specifications guide LLMs in program generation and validation. 

SDD introduces a new challenge: the quality of the generated specifications. 
Formal verification tools provide strong guarantees only for the specifications they are asked to prove~\cite{verus2024,leino2010dafny}. 
A program may be verified against a specification that is incomplete, overly restrictive, redundant, or inconsistent with the intended abstraction. 
In such cases, verification success can create a \emph{false sense of correctness}. 
This problem becomes more pressing when LLMs generate specifications at scale~\cite{xie2025effective,ma2025specgen,ye2026verina}. 
LLMs can produce hundreds of specifications and code in a single run, faster than a human expert can review. 
Yet LLM-generated specifications are often not ready for direct consumption by downstream code-generation or verification tools. 
They may express the same constraint in many syntactic forms, omit necessary assumptions, confuse a general concept with a special case, or produce a flat collection of specifications without clear relations among them. 
Therefore, the bottleneck shifts from specification generation to \emph{organization and validation.}

This paper studies the problem: given a flat set of Hoare-style specifications, how can we remove semantic redundancy, recover the refinement structure, and surface suspicious specifications before they are used in downstream tasks? 
Our key observation is that Hoare-style specifications are not merely pieces of text; they are logical objects ordered with relations. 
From a structuralist perspective, a specification is determined not only by its syntactic form, but also by the \emph{network of relations} it induces with other specifications.
A Hoare-style specification is characterized by the specifications it refines, the specifications that refine it, and the proof or implementation obligations that can be transported along these relations. 
Thus, two syntactically different specifications are equivalent under certain refinement relations, whereas a specification that appears plausible locally may be exposed as suspicious when its expected refinement relations are missing or when it induces unexpected ones.

We present \tool, a refinement-aware framework for reorganizing LLM-generated Hoare-style specifications. 
\tool first partitions specifications by function signature and checks the refinement relation within each group. 
Mutually implying specifications are placed in the same equivalence class, allowing \tool to remove semantic duplicates rather than only syntactic duplicates. 
Rather than inspecting each LLM-generated specification in isolation, \tool organizes specifications by their logical relations. 
The remaining specifications are then organized into a partially ordered structure, where edges represent implication-based refinement relationships. 
The structure serves as a semantic map of the specification space: refinement edges identify opportunities for code reuse, and abnormal structures may reveal potential defects. 

\tool is designed for large-scale specifications.
It does not assume that LLM-generated specifications are correct or that any corresponding code is generated or provided. 
The soundness of the retained refinement edges depends on the trusted background theory and on the underlying prover successfully discharging implication queries. 
When an expected domain structure is available, deviations can be flagged for inspection; without such a reference, the recovered structure does not by itself determine whether a specification is defective.

We instantiate \tool for Verus and Dafny specifications and evaluate it on \datatotal specifications from existing benchmarks.
Our evaluation shows that \tool identifies 4,727 specifications as semantic duplicates and recovers 961 nontrivial specification orders.
In downstream code generation across three datasets and three LLMs (GPT-5.5, Claude Haiku 4.5, and Qwen3.8-flash), \tool reduces aggregate token consumption by 23.33\% relative to the baseline and achieves an average task-reuse rate of 20.94\% across the nine dataset--model settings.

This paper makes the following contributions: 
\begin{itemize}
    \item We formulate refinement-aware reorganization for LLM-generated Hoare-style specifications and define a refinement-based structure over them, which we use to construct specification posets and lattices that support semantic redundancy identification, modular structure recovery, and implementation reuse.
    \item We present \tool, an automated framework that mines refinement relations, reorganizes flat specification sets, and produces structured specifications for downstream code generation and verification.
    \item We evaluate \tool on Verus and Dafny specification datasets, showing its effectiveness in recovering structure and code generation tasks.
\end{itemize}

\section{Preliminaries}
\label{sec:preliminary}

This section introduces the logical foundation of \tool.
We first define first-order assertions and Hoare-style function specifications, and then introduce refinement-based orderings for function and class specifications. 

\subsection{First-Order Assertions}
\label{subsec:fol-assertions}

We work with standard first-order logic~\cite{fol}.
Let $\mathcal{F}$ and $\mathcal{P}$ be disjoint sets of function and predicate symbols, respectively. 
Let $v$ range over program variables and $x$ over logical variables bound by quantifiers.
Terms $t$ and formulas $\varphi$ are given by:
\[
\begin{array}{cl}
t ::= &
v \mid x \mid \operatorname{old}(v)
  \mid f(t_1,\ldots,t_n)
\\[1mm]
\varphi ::= &
\mathit{true} \mid \mathit{false}
  \mid P(t_1,\ldots,t_n) \mid t_1=t_2
  \mid \neg\varphi \mid \varphi\wedge\varphi
\\
& \mid \varphi\vee\varphi
  \mid \varphi\Rightarrow\varphi
  \mid \forall x.\varphi \mid \exists x.\varphi .
\end{array}
\]
Here $f\in\mathcal{F}$ and $P\in\mathcal{P}$.
The term $\operatorname{old}(v)$ is permitted only in
postconditions.
We fix a background theory $\mathcal{T}$ for the non-logical symbols. 
An admissible program state $\mathcal{M}$ assigns values to program variables over an interpretation satisfying $\mathcal{T}$. 
Logical variables are interpreted by the usual first-order variable assignment. For a finite set of formulas $\Phi$, satisfaction is lifted pointwise:
$
\mathcal{M}\vDash\Phi
\quad\Longleftrightarrow\quad
\forall\varphi\in\Phi.\ \mathcal{M}\vDash\varphi .
$
Equivalently, we identify $\Phi$ with the conjunction $\bigwedge\Phi$, where the empty conjunction is $\mathit{true}$.

Postconditions may refer to both initial and final values of program variables. 
We write $(\mathcal{M},\mathcal{M}')\vDash\Phi$ when formulas in $\Phi$ are evaluated over a pair of states sharing the same interpretation of the non-logical symbols. 
An unqualified program variable is interpreted in the final state $\mathcal{M}'$, while $\operatorname{old}(v)$ is interpreted as the value of $v$ in the initial state $\mathcal{M}$.

\subsection{Specifications}
\label{subsec:function-spec}

A Hoare-style function specification~\cite{NANEVSKI_MORRISETT_BIRKEDAL_2008,10.1145/363235.363259} is a pair
$
Spec=\langle\Phi_{\mathit{pre}},\Phi_{\mathit{post}}\rangle,
$
where $\Phi_{\mathit{pre}}$ and $\Phi_{\mathit{post}}$ are finite sets of formulas denoting the precondition and postcondition, respectively. 
Preconditions are evaluated over an initial state; postconditions are evaluated over a pair of initial and final states.
For a function with a return value, the final observation $\mathcal{M}'$ includes a distinguished variable $\mathit{result}$ interpreted as the returned value.
Preconditions do not refer to this variable.

Let $\mathcal{M}\xrightarrow{c}\mathcal{M}'$ denote that executing program $c$ from state $\mathcal{M}$ terminates with final observation $\mathcal{M}'$. We say that $c$ satisfies $Spec$ in state $\mathcal{M}$, written $\mathcal{M},c\vDash Spec$, iff
\[
\mathcal{M}\vDash\Phi_{\mathit{pre}}
\quad\Longrightarrow\quad
\forall\mathcal{M}'.\
\mathcal{M}\xrightarrow{c}\mathcal{M}'
\Longrightarrow
(\mathcal{M},\mathcal{M}')\vDash\Phi_{\mathit{post}}.
\]
Thus, specifications have a partial-correctness interpretation:
if the precondition holds and execution terminates, the
postcondition must hold. 
We write $c\vDash Spec$ iff $\mathcal{M},c\vDash Spec$ for every admissible initial state $\mathcal{M}$.

\subsection{Refinement-based Ordering}
\label{subsec:lattice}

We compare assertions interpreted in the same context. 
A \emph{state context} ranges over admissible single states,
while a \emph{transition context} ranges over admissible pairs of initial and final states. 
Let $\kappa\in\{\mathit{state},\mathit{transition}\}$ denote the context.
We write $\mathcal{T}\models_{\kappa}\psi$ when $\psi$ holds under every admissible interpretation and valuation in context $\kappa$; free variables are universally quantified.

\noindent\textbf{Assertion ordering.}
For assertions $\varphi_1$ and $\varphi_2$ in the same context, define:
$
\varphi_1\sqsubseteq_{\kappa}\varphi_2
\quad\Longleftrightarrow\quad
\mathcal{T}\models_{\kappa}
(\varphi_1\Rightarrow\varphi_2).
$
We omit the subscript $\kappa$ when the context is clear and never compare assertions from different contexts directly.
Under this convention, smaller elements are logically stronger:
$\varphi_1$ refines $\varphi_2$ when $\varphi_1$ entails $\varphi_2$.
We write $\varphi_1\equiv\varphi_2$ iff they mutually entail each other in the same context, and let $[\varphi]$ denote the resulting equivalence class. Within either context, the lifted relation $\sqsubseteq$ is a partial order on equivalence classes of formulas. 
It induces a bounded distributive lattice:
\[
[\varphi_1]\sqcap[\varphi_2]
  =[\varphi_1\wedge\varphi_2],
\qquad
[\varphi_1]\sqcup[\varphi_2]
  =[\varphi_1\vee\varphi_2].
\]
Its bottom element is $[\mathit{false}]$, since
$\mathit{false}$ entails every formula, and its top element
is $[\mathit{true}]$, since every formula entails
$\mathit{true}$.

For finite sets of formulas in the same context, define:
\[
\Phi_1\sqsubseteq_{\kappa}\Phi_2
\quad\Longleftrightarrow\quad
\mathcal{T}\models_{\kappa}
\left(\bigwedge\Phi_1\Rightarrow\bigwedge\Phi_2\right).
\]

\noindent\textbf{Specification ordering.}
We compare function specifications with compatible signatures and a fixed correspondence between their input, output, and state observations. 
Thus, their preconditions are interpreted in a common state context and their postconditions in a common transition context.

For $Spec_i=\langle pre_i,post_i\rangle$, where $pre_i$ and
$post_i$ abbreviate $\Phi_{\mathit{pre}_i}$ and
$\Phi_{\mathit{post}_i}$, respectively, define:
\begin{equation}
\label{eq:spec-lattice}
\inferrule{
    pre_2\sqsubseteq pre_1 \\
    post_1\sqsubseteq post_2
}{
    \langle pre_1,post_1\rangle
    \sqsubseteq_s
    \langle pre_2,post_2\rangle
}
\end{equation}
The precondition premise uses the state context; the postcondition premise uses the transition context. 
This componentwise behavioural-subtyping rule allows a refining specification to weaken the precondition and strengthen the postcondition.
We write $Spec_1\equiv_s Spec_2$ iff
$Spec_1\sqsubseteq_s Spec_2$ and
$Spec_2\sqsubseteq_s Spec_1$, and write $[Spec]$ for an equivalence class under $\equiv_s$. 


\subsection{Ambient Specification Lattice}
\label{subsec:ambient-lattice}

Consider all expressible Hoare-style specifications over a fixed compatible signature, quotiented by $\equiv_s$. 
The state-assertion and transition-assertion lattices are bounded and distributive. 
Reversing the precondition order and retaining the postcondition order therefore yields a bounded distributive lattice of specification classes. 
Its meet and join are:
\vspace{-3pt}
\[
\langle pre_1,post_1\rangle
\sqcap
\langle pre_2,post_2\rangle
=
\langle pre_1\vee pre_2,\ post_1\wedge post_2\rangle,
\]
\[
\langle pre_1,post_1\rangle
\sqcup
\langle pre_2,post_2\rangle
=
\langle pre_1\wedge pre_2,\ post_1\vee post_2\rangle.
\]
These equations are understood modulo $\equiv_s$. 
The bottom and top elements are:
\[
\bot_s=[\langle\mathit{true},\mathit{false}\rangle],
\qquad
\top_s=[\langle\mathit{false},\mathit{true}\rangle].
\]
Here $\bot_s$ is the strongest element in the componentwise order. 
Its precondition holds in every state, but no terminating execution can establish its postcondition. 
Under partial-correctness semantics, a program with no terminating executions nevertheless satisfies it. 
Dually, $\top_s$ is the weakest element: its precondition is false, so it imposes no obligation on a program.

\begin{definition}[Specification Poset]
\label{def:spec-poset}
Let $\mathcal{X}$ be a set of Hoare-style specifications
with compatible signatures and a common observation
vocabulary. The relation induced by $\sqsubseteq_s$ on
$\mathcal{X}/\equiv_s$ is reflexive, antisymmetric, and
transitive. Thus,
$
(\mathcal{X}/\equiv_s,\sqsubseteq_s)
$
is a partially ordered set.
\end{definition}

The ideal order on $\mathcal{X}/\equiv_s$, containing all valid refinement relations between specifications in $\mathcal{X}$, is an induced sub-poset of the ambient specification lattice. 
It need not itself be a lattice: the meet or join of two elements may be absent from $\mathcal{X}$.
The relations established by an automated prover need not recover this entire ideal order. 
Provided that every accepted proof obligation is valid, the transitive closure of the established relations is sound with respect to the ideal order. 
Failure to establish a relation does not, by itself, establish incomparability.
Mathematically, a finite collection can be extended to its \emph{lattice closure} by adding missing meets and joins.
The sublattice generated by a finite collection is finite because the ambient lattice is distributive. 
Throughout this paper, we use \emph{specification order} for the order over input specifications and reserve \emph{specification lattice} for the ambient lattice or an explicitly constructed lattice closure. 
The implementation represents the proved portion of the specification order; we do not infer absent relations from failed proof attempts.

\subsection{Class Specification Ordering}
\label{subsec:class-spec}

A class specification is a tuple
$
\mathcal{C}=(\Sigma,Inv,Init,\mathcal{S}),
$
where $\Sigma$ is a set of typed attribute variables;
$Inv$ is a finite set of class invariants intended to hold in visible object states; $Init$ is an initialization assertion intended to hold after construction; and $\mathcal{S}$ maps method names to Hoare-style specifications.
We write $\mathrm{dom}(\mathcal{S})$ for the set of methods for which specifications are provided. 
Let $\mathrm{State}(\Sigma)$ be the set of well-typed assignments to the attributes in $\Sigma$.
Consider
\vspace{-2.5pt}
\[
\mathcal{C}_1=(\Sigma_1,Inv_1,Init_1,\mathcal{S}_1),
\qquad
\mathcal{C}_2=(\Sigma_2,Inv_2,Init_2,\mathcal{S}_2).
\]
An abstraction function from $\mathcal{C}_1$ to
$\mathcal{C}_2$ has type

\[
\alpha:
\mathrm{State}(\Sigma_1)
\rightarrow
\mathrm{State}(\Sigma_2).
\]
For a superclass state assertion $A$ and postcondition $Q$,
the pullback $\alpha^\ast$ is characterized by
\vspace{-2.5pt}
\[
s\vDash\alpha^\ast(A)
\quad\Longleftrightarrow\quad
\alpha(s)\vDash A,
\]
\[
(s,s')\vDash\alpha^\ast(Q)
\quad\Longleftrightarrow\quad
(\alpha(s),\alpha(s'))\vDash Q.
\]
The pullback of a method specification applies these translations to its precondition and postcondition, respectively, leaving method arguments and return values unchanged. 
We require the abstraction to map admissible states to admissible states and the required pullbacks to be expressible in the assertion language. 
Specifications of corresponding methods must have compatible argument and return types.

We write $\mathcal{C}_1\sqsubseteq_c\mathcal{C}_2$ when there exists such an abstraction function $\alpha$ satisfying:
\begin{equation}
\label{eq:classorderrule}
\inferrule{
    \alpha:
    \mathrm{State}(\Sigma_1)
    \rightarrow
    \mathrm{State}(\Sigma_2)
    \\
    Inv_1\sqsubseteq\alpha^\ast(Inv_2)
    \\
    Init_1\sqsubseteq\alpha^\ast(Init_2)
    \\
    \mathrm{dom}(\mathcal{S}_2)
    \subseteq
    \mathrm{dom}(\mathcal{S}_1)
    \\
    \forall m\in\mathrm{dom}(\mathcal{S}_2).\
    \mathcal{S}_1(m)
    \sqsubseteq_s
    \alpha^\ast(\mathcal{S}_2(m))
}{
    (\Sigma_1,Inv_1,Init_1,\mathcal{S}_1)
    \sqsubseteq_c
    (\Sigma_2,Inv_2,Init_2,\mathcal{S}_2)
}
\end{equation}
The invariant and initialization premises require the subclass assertions to imply the corresponding superclass assertions after abstraction. 
The method premise requires each superclass method to be provided with a compatible specification: the subclass method may accept more inputs and guarantee stronger outputs.
The identity state abstraction witnesses reflexivity.
If $\alpha$ witnesses
$\mathcal{C}_1\sqsubseteq_c\mathcal{C}_2$ and $\beta$
witnesses $\mathcal{C}_2\sqsubseteq_c\mathcal{C}_3$,
their composition witnesses the corresponding relation from $\mathcal{C}_1$ to $\mathcal{C}_3$. 
In particular, pullback is compatible with composition:
$
\alpha^\ast(\beta^\ast(A))
\equiv
(\beta\circ\alpha)^\ast(A),
$
where equivalence is logical equivalence for assertions and componentwise logical equivalence for specifications.
Pullback also preserves refinement. 
Hence $\sqsubseteq_c$ is a preorder. Mutual refinement induces an equivalence relation $\equiv_c$, and quotienting by
$\equiv_c$ yields a partial order. 
\section{Motivating Example}
\label{sec:motivating}

Consider a drawing system that reasons about shapes described by four ordered points. 
An LLM produces the flat collection of Verus specifications in \autoref{lst:flat}. 

\subsection{Predicate Relations}

\noindent\textbf{Equivalence Relation.}
The predicate \texttt{is\_parallelogram} (line~\ref{line:para1}) describes a parallelogram uses parallel opposite sides while \texttt{paralgram\_diag} (line~\ref{line:para3}) using diagonals that bisect one another.
Under the usual exact coordinate definitions of these geometric operations, and the shared non-degeneracy conditions supplied by \texttt{well\_formed\_quad}, each characterization implies the other:
$
    \mathit{is\_parallelogram}
    \equiv
    \mathit{paralgram\_diag}.
$
These predicates can therefore occupy one equivalence class in the recovered order. 

\noindent\textbf{Direct Relation.}
The body of \texttt{is\_rhombus} (line~\ref{line:rhombus}) explicitly contains \texttt{is\_quadrilateral(a,b,c,d)} (line~\ref{line:quad}) as a conjunct. Hence
$
    \mathit{is\_rhombus}\sqsubseteq\mathit{is\_quadrilateral}.
$
This implication follows directly from the syntax of the predicate body; no geometric lemma is needed.

\noindent\textbf{Structural Relation.}
The body of \texttt{is\_square} (line~\ref{line:square}) contains the same predicate conjuncts as \texttt{is\_rectangle} (line~\ref{line:rect}), together with \texttt{all\_sides\_equal}. 
Although \texttt{is\_square} does not call \texttt{is\_rectangle},
containment of the normalized conjunct sets establishes
$
    \mathit{is\_square}\sqsubseteq\mathit{is\_rectangle}.
$
This relationship requires comparison of the two bodies rather than
a lookup for an explicitly named predicate.

\noindent\textbf{Inferred Relation.}
The definition of \texttt{is\_rhombus} does not mention \texttt{is\_parallelogram}. 
Nevertheless, for four distinct, appropriately non-degenerate points in Euclidean geometry, four equal successive sides imply that opposite sides are parallel.
Given the corresponding coordinate definitions or verified lemmas,
the entailment query establishes
\[
    \mathit{is\_rhombus}\sqsubseteq\mathit{is\_parallelogram}.
\]
Unlike the preceding dependencies, this implication requires geometric reasoning. 
It also has a concrete use: a caller that has proved \texttt{is\_rhombus(a,b,c,d)} can use the verified implication to discharge the \texttt{is\_parallelogram(a,b,c,d)} precondition of \texttt{comp\_area} (line~\ref{line:comparea}).

\begin{figure}[htp!]
    \input{chapters/code/flatspec}
    \caption{Flat geometric specifications (abridged).}
    \label{lst:flat}
\end{figure}

\subsection{Specification Refinement}
\label{subsec:moti_spec_refine}
The two area functions have the same signature and guarantee the same result, but \texttt{comp\_area2} requires a rectangle whereas \texttt{comp\_area} requires only a parallelogram. 
Since $\mathit{is\_rectangle}\sqsubseteq\mathit{is\_parallelogram}$, the precondition of \texttt{comp\_area2} implies that of \texttt{comp\_area}. Their postconditions are identical. 
By the Hoare-style specification ordering in \autoref{sec:preliminary},
$
    \mathit{Spec}(\texttt{comp\_area})
    \sqsubseteq_s
    \mathit{Spec}(\texttt{comp\_area2}).
$
Consequently, an implementation verified against the \texttt{comp\_area} contract can be reused where the \texttt{comp\_area2} contract is required. 
Notice the direction: requiring only a parallelogram gives \texttt{comp\_area} the broader input domain. 

\subsection{Consistency Diagnosis}
\noindent\textbf{A spurious edge.}
The written \texttt{triangle\_height} predicate (line~\ref{line:th}) requires $b,c,d$ to be collinear and $ad$ to be perpendicular to their line. 
In contrast, \texttt{well\_formed\_quad} (line~\ref{line:wfq}) excludes three collinear triples but forgets $\neg\mathit{collinear}(b,c,d)$.
The written predicates therefore imply
$
    \mathit{triangle\_height}
    \sqsubseteq
    \mathit{is\_quadrilateral}.
$
It is \emph{spurious relative to the intended shape hierarchy} if the user requires every triple of quadrilateral vertices to be non-collinear. 
Comparing the proved edge with that requirement points to the omitted condition in \texttt{well\_formed\_quad};
the system cannot infer the user's geometric intent from the predicate names alone.

\noindent\textbf{A missing edge.}
Opposite sides having equal lengths are often used as another characterization of a parallelogram. 
One might therefore expect
$
    \mathit{paralgram\_sides}
    \sqsubseteq
    \mathit{paralgram\_diag},
$
and ultimately equivalence between these two predicates.
The expectation does not hold for the written specifications.
The body of \texttt{paralgram\_sides} (line~\ref{line:para2}) checks only opposite-side lengths.
For
$
    a=(0,0),\quad b=(1,0),\quad
    c=(0,1),\quad d=(1,1),
$
we have $|ab|=|cd|$ and $|bc|=|da|$, but the diagonals
$ac$ and $bd$ have different midpoints. 
The four successive edges form a self-intersecting shape. 
This is a counterexample to the expected implication, rather than merely an SMT timeout.
If the intended domain admits only simple, non-degenerate
quadrilaterals, \texttt{paralgram\_sides} needs that point-order
condition before the familiar geometric characterization applies.
Adding only the current \texttt{well\_formed\_quad} predicate
would not repair this example: these four points also satisfy
all of its written non-collinearity checks. The absent edge
therefore directs attention to a missing shape assumption.

\subsection{Modular Identification}

\begin{figure*}[htp!]
\centering
\includegraphics[width=0.85\linewidth]{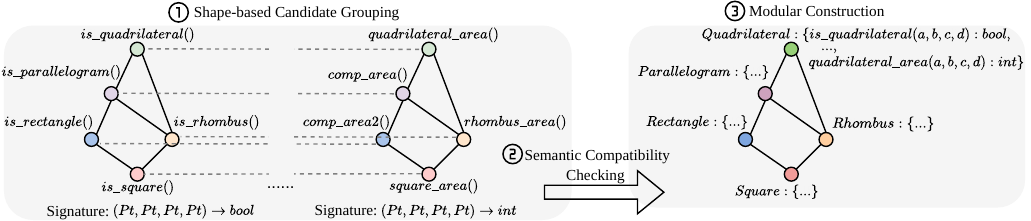}
\caption{Shape-based recovery of specification modules. 
Given multiple specification orders with the same relational structures, 
\tool aligns specification nodes across modules and groups them 
into class-level candidates $C_{quad},\ldots,C_{square}$.}
\label{fig:module_ident}
\end{figure*}

In object-oriented programming style, we want to extract modular structure from the flat geometric specification set for the drawing system. \autoref{fig:module_ident} illustrates how \texttt{Quadrilateral}, \texttt{Parallelogram}, \texttt{Rectangle}, \texttt{Rhombus}, and \texttt{Square} modules are constructed.

\noindent\textbf{Shape-based candidate grouping.}
We first identify isomorphic specification orders among the resulting orders from 
\autoref{subsec:moti_spec_refine}. As shown in \autoref{fig:module_ident}, we group two partially ordered sets over functions of the types \texttt{(Pt, Pt, Pt, Pt) $\rightarrow$ bool} and \texttt{(Pt, Pt, Pt, Pt) $\rightarrow$ int}. We omit \texttt{quadrilateral\_area()}, \texttt{rhombus\_area()}, and \texttt{square\_area()} in \autoref{lst:flat} as they share the same format as \texttt{comp\_area()} and \texttt{comp\_area2()}.

\noindent\textbf{Semantic compatibility checking.}
Next, we group aligned invariants and specifications across candidate groups into $n$ sets. For example, \texttt{is\_quadrilateral()} and \texttt{quadrilateral\_area()} are grouped into $C_{quad}$; \texttt{is\_parallelogram()} and \texttt{comp\_area()} are grouped into $C_{paral}$. Here, five nodes in the isomorphic order structure; therefore, five sets. Then, we check whether the definitions and context are semantically compatible in each set. For example, we check whether the definitions of \texttt{Pt}, \texttt{all\_sides\_equal()}, and other shared predicates are semantically equivalent in two orders.

\noindent\textbf{Modular construction.}
Then, we apply \autoref{eq:classorderrule} to check whether the $\sqsubseteq_c$ relation holds for each pair of candidate groups, such as $C_{paral} \sqsubseteq_c C_{quad} $.
Given all edges verified by the $\sqsubseteq_c$ relation, we identify each candidate group as a module. For example, we construct $C_{quad}$ as a \texttt{Quadrilateral} module with an invariant \texttt{is\_quadrilateral()} and a method \texttt{quadrilateral\_area()}. The $\sqsubseteq_c$ relation indicates the inheritance of two groups, such as \texttt{Quadrilateral} being the superclass of \texttt{Parallelogram}; similarly for  \texttt{Square} and \texttt{Rectangle}, and \etc.
\section{Methodology}
\label{sec:method}


\begin{figure}[t]
\centering
\includegraphics[width=0.7\linewidth]{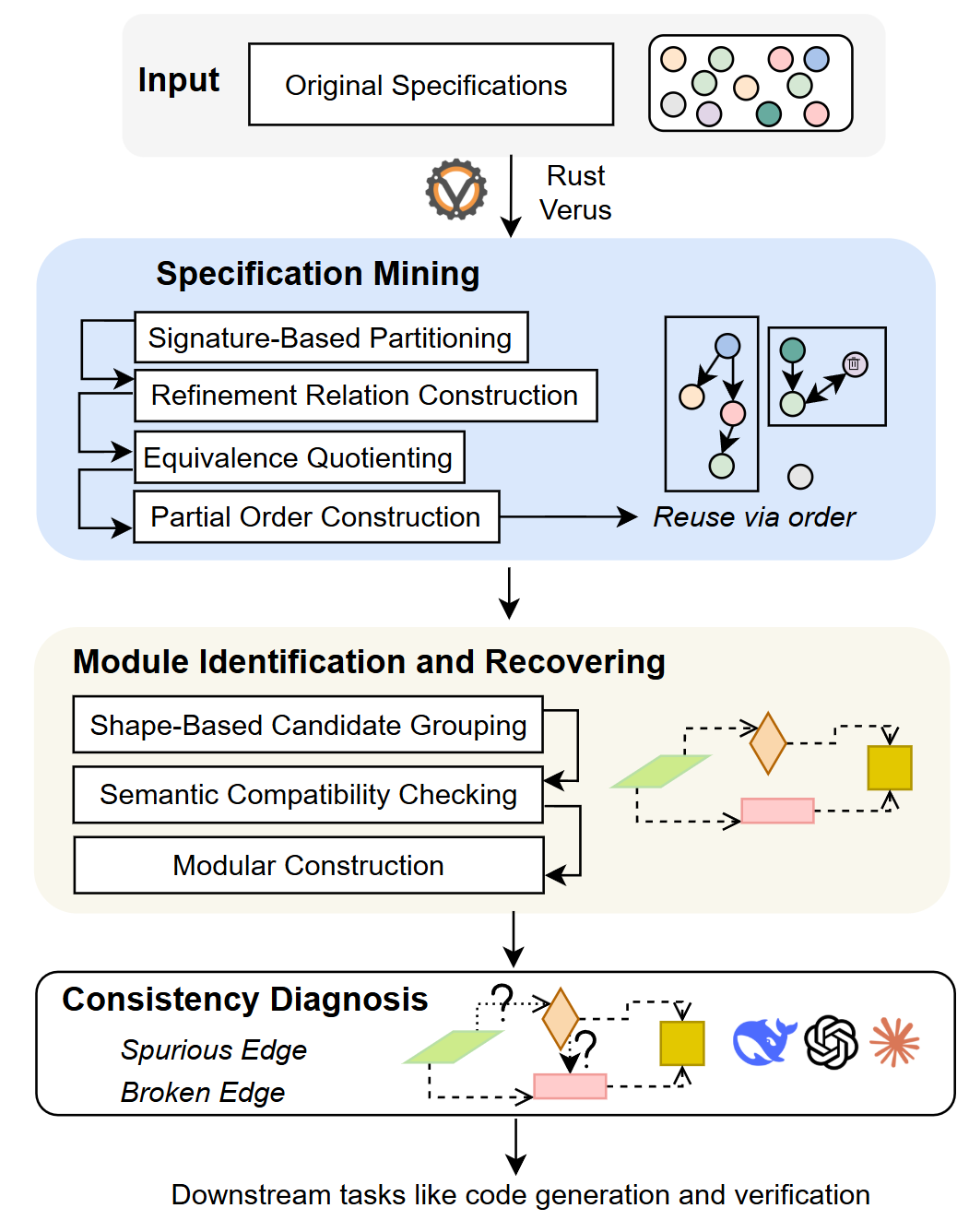}
\caption{An overview of \tool}
\label{fig:pipeline}
\end{figure}

\autoref{fig:pipeline} illustrates the overall workflow of \tool.
First, it takes a flat collection of formal specifications as input.
Second, it performs the \emph{specification mining} that 
partitions the input specifications by function signature, so that specifications written over the same logical context are comparable for refinement ordering;
checks pairwise implication relations within each signature-based partition; collapses mutually equivalent specifications into canonical representatives;
and organizes the remaining representatives into a partially ordered set induced by $\sqsubseteq_s$. 
Third, \tool structurally and semantically merges aligned orders across different function signatures into potential class-level modules. 
Finally, \tool labels potential specification defects from the inconsistency between the recovered order and expected domain structures, and sends them to humans for manual diagnosis and validation. 
%

\subsection{Specification Relation Mining}
\label{subsec:spec-relation-mining}

In this step, \tool identifies equivalent duplicates and constructs a partially ordered set to describe refinement relations among the specifications via the following steps.

\subsubsection{Signature-Based Partitioning}

\tool first partitions the input specifications according to their function type signatures. Specifications with the same function type signature will be grouped together. For example, \texttt{comp\_area()} in \autoref{lst:flat} has the signature \texttt{(Pt, Pt, Pt, Pt) $\rightarrow$ int}. Given a new function with four parameters with different names but also of type \texttt{Pt} and returning a value of type \texttt{int}, it will be grouped with \texttt{comp\_area} as they have the same type signature.

This step is necessary because the next step pairwise compares the implication relation of two specifications; however, specifications with different signatures are not directly comparable in terms of their variables, parameters, return values, and post-state observations from different logical contexts.
This step effectively avoids ill-typed implication queries between incomparable specifications in the next step.

\subsubsection{Refinement Relation Construction}

\tool checks the refinement relation of $\sqsubseteq_s$ between each pair of specifications from the same signature group. 
Specifically, for any two Hoare-style specifications
$S_1=\langle pre_1, post_1\rangle$ and $S_2=\langle pre_2, post_2\rangle$, \tool constructs two logical implication queries, $S_1 \sqsubseteq_s S_2$ and $S_2 \sqsubseteq_s S_1$, defined in \autoref{eq:spec-lattice}, and verifies them using an SMT solver or a backend verifier. The verified relations will form a directed graph inside a signature group,
where an edge from $S_1$ to $S_2$ indicates that $S_1 \sqsubseteq_s S_2$.
%

\subsubsection{Equivalence Quotienting}
\label{subsec:equivalent}
In this step, \tool identifies semantic equivalence quotients, $\equiv_s$, among specification refinement relations.
Recall that two specifications are semantically equivalent when
they mutually imply each other:
$
S_1 \equiv_s S_2
\quad\text{iff}\quad
S_1 \sqsubseteq_s S_2 \wedge S_2 \sqsubseteq_s S_1 .
$
As discussed in \autoref{sec:preliminary}, if $S_1 \equiv_s S_2$, then for any implementation $c$, $c \vDash S_1$ holds if and only if $c \vDash S_2$ holds. Intuitively, they are describing the same functionality. 
%
For each equivalence class, \tool keeps one canonical representative and marks and removes the remaining specifications as redundant. 
The representative can be chosen by a deterministic rule, such as the earliest occurrence, the shortest normalized formula, or the solver-normalized form. 
After quotienting, every remaining pair of specifications is non-equivalent.
It turns semantic equivalence into syntactic uniqueness, thereby making the subsequent partial order construction antisymmetric.

\subsubsection{Partial Order Construction}

Now, \tool uses remaining refinement relations to
construct a partial order over the representatives. The relation
$\sqsubseteq_s$ is reflexive and transitive by construction. 
Antisymmetry holds because each $\equiv_s$-equivalence class has been collapsed into a single representative. 
Therefore, the remaining specifications must form a partial order.
\tool represents this partial order as a Hasse diagram by removing transitive edges. 
Each edge
$
S_1 \rightarrow S_2
$
denotes that $S_1 \sqsubseteq_s S_2$ and there is no intermediate
specification $S_m$ such that $S_1 \sqsubseteq_s S_m \sqsubseteq_s S_2$. 
The edge is directed from the
stronger specification to the weaker one. 
Thus, lower nodes correspond to stronger specifications, and upper nodes correspond to weaker specifications.
The bottom element, if present, is the strongest specification in the group,
while the top element is the weakest.
In the rest of the paper, we refer to this structure as a specification order.
When the order admits the required meet and join operations, it can also be
viewed as a specification lattice. 

\subsubsection{Reuse Specifications via the Order}
\label{subsec:method-reuse}
\tool identifies reusable relations from partially ordered specifications by $\sqsubseteq_s$.
%
Consider two specifications $S_1$ and $S_2$ with the same function signature. 
If $S_1 \sqsubseteq_s S_2$, then every implementation satisfying $S_1$ also
satisfies $S_2$. In any state satisfying $pre_2$, the implication
$pre_2 \Rightarrow pre_1$ ensures that the implementation of $S_1$ is
applicable. After execution, the implementation establishes $post_1$, and the
implication $post_1 \Rightarrow post_2$ ensures that the requirement of $S_2$
also holds. Therefore, the implementation of the stronger specification $S_1$
can be reused to discharge the weaker specification $S_2$.
This gives a bottom-up (stronger-first) generation order in specification-based code generation. Weaker specifications can then be satisfied via reuse of stronger ones, without the need to generate from scratch. 

Reusing is sound with respect to the properties expressed in the specifications (as we prove in \autoref{subsec:theoretical-guarantees}). For properties not in the functional specification, such as efficiency, reusing might be undesirable. For example, \texttt{return\_element()} returns an arbitrary element of the array in $O(1)$. Reusing the implementation from \texttt{min\_array()} also satisfies it, but in $O(n)$ complexity. When efficiency does matter, it should be stated in the specification itself. Then, the previous reuse relation may no longer hold.
%

\subsection{Module Identification and Recovery}
\label{subsec:recovering-class-modules}
The specification order only captures relations among specifications with the same function signature. 
However, other relations, such as object-oriented modular abstractions, are typically hidden in methods with different signatures. 
To solve this, \tool further identifies class-level structure, \ie module abstractions, among the flat specification set via the following two steps.



\subsubsection{Shape-Based Candidate Grouping}
Recall that \emph{relation mining} identifies specification posets and represents the order as Hasse diagrams.
Here, \tool groups the specification orders by the shape of their Hasse diagrams. Two orders are
\emph{shape-compatible} if their Hasse diagrams are isomorphic. 
Formally, $\mathcal{X}_1$ and $\mathcal{X}_2$ are \emph{shape-compatible}, if there is a bijection $f: \mathcal{X}_1 \rightarrow \mathcal{X}_2$ such that for all $s_1, s_2 \in \mathcal{X}_1$: $s_1 \sqsubseteq_s s_2 \Leftrightarrow f(s_1) \sqsubseteq_s f(s_2)$. Isomorphism is solvable in quasi-polynomial time~\cite{Babai15}.
\tool then treats each shape-compatible order group as a candidate module.
Intuitively, the shape-based grouping lifts the reuse relations at the function level to potential abstract inheritance relations at the module level.
%
We observed that the shape alone is not sufficient for module recovery. 
A direct counterexample is that any order with two elements can be grouped because they are all in the shape $a \sqsubseteq_s b$. 
Therefore, \tool passes each shape-based candidate group to a semantic compatibility check.

\subsubsection{Semantic Compatibility Checking}

\tool checks whether the
aligned nodes in each shape-based candidate group are semantically compatible. Intuitively, specifications aligned
at the same position should describe the same abstraction level. 
Semantic compatibility can be supported by shared predicates, shared invariants, or common domain concepts.
Given a candidate group $G$ and an alignment location $loc$, let
$M_{loc}$ be the set of specifications located at $loc$ across all orders in $G$. \tool semantically checks whether $M_{loc}$ forms a compatible context of object invariants, abstraction predicates, and class-level concepts under \autoref{eq:classorderrule}.
%

%
\autoref{alg:mod} shows the overall process of module identification, including \emph{shape-based candidate grouping} and \emph{semantic compatibility checking}.
We take a specification order set $L$ as the input and return the resulting module orders $C$. The \textsc{GroupByShape} function (line 2) partitions $L$ into groups of structurally
isomorphic orders, so that every order within a group shares the same shape and node positions.
For each group $g$ (lines 3--18), the algorithm builds a single module order $C_g$.
It first picks an arbitrary reference order $l_0 \in g$ (line 4) and initialises
$C_g$ as an empty order isomorphic to $l_0$ (line 5), so that $C_g$ inherits the shared shape. 
For every node $(loc, p_0)$ of the reference order, it initializes an empty method set $M_{p_0}$ (line 7) and, iterating over all orders $sl$ in the group (lines 8--10), collects the specification $s = sl(loc)$ located at the same position. Because each order
corresponds to one function signature, the gathered specifications carry distinct signatures and together constitute the methods of a single module.
Finally, the algorithm validates the constructed module order (lines 13--18).
For every edge $(p, q)$ of $C_g$, it checks whether the module ordering
$\langle M_p \rangle \sqsubseteq_c \langle M_q \rangle$ holds (line 15), and if any edge fails, $C_g$ is rejected. This check confirms the ordering and lifts to the module-level relation $\sqsubseteq_c$ defined in \autoref{eq:classorderrule}. Only module orders that pass this validation are added to the result $C$ (lines 16--17). After all groups are processed, \tool returns the module order set $C$ (line 19).

\begin{algorithm}[ht]
\caption{Module Identification Algorithm}
\small
\label{alg:mod}
    \begin{algorithmic}[1]
        \Require{$\mathit{L}$: a set of specification orders}
        \Ensure{$\mathit{C}$: a set of module orders}
        \State $\mathit{C} \gets \emptyset$
        \State $\mathit{G} \gets \textsc{GroupByShape}(\mathit{L})$
        \Comment{partition $\mathit{L}$ into structurally isomorphic groups}
        \ForAll{$g \in \mathit{G}$}
            \State $l_0 \gets g$ \Comment{choose a reference order}
            \State $C_g \gets $ init an empty isomorphic module order from $l_0$
            \ForAll{$(loc,p_0) \in \mathrm{getNodes}(l_0)$}
                \State $M_{p_0} \gets \emptyset $ \Comment{Init a method set for a module}
                \ForAll{$sl \in g $}
                \State $s \gets sl(loc)$ \Comment{Get the spec in order $sl$}
                \State $M_{p_0} \gets M_{p_0} \cup \{\, s \,\}$
                \EndFor
                \State $C_g(loc) \gets M_{p_0}$
            \EndFor
            \State $check \gets true $
            \ForAll{$(p, q) \in \mathrm{getEdges}(C_g)$ }
              \If {$\neg$verify $\langle M_p \rangle \sqsubseteq_c \langle M_q \rangle$}
              \State $check \gets false $
              \State break \Comment{validate if $C_g$ correct}
              \EndIf
            \EndFor
            \If{$check$}
            \State $\mathit{C} \gets \mathit{C} \cup \{\, C_g \,\}$
            \EndIf
        \EndFor
        \State \Return $\mathit{C}$
    \end{algorithmic}
    
\end{algorithm}

Identified modules from \autoref{alg:mod} are always semantically correct (see \autoref{subsec:theoretical-guarantees}); however, the solution from \textsc{GroupByShape} is not unique. Specifically, if there is a shape-compatible order group of size $n$ whose shapes contain $2m$ rotationally symmetric nodes, there will be $2^{mn}$ alignments when getting nodes by location (at line 6); therefore, $2^{mn}$ solutions. All of those solutions are semantically correct but may be beyond users' intentions, which requires manual confirmation. However, we observe that the likelihood of having a rotationally symmetric structure is very low, especially when the order size is large, which makes this limitation acceptable.
In evaluation, we found that only 143 out of 961 orders are rotationally symmetric in 14 shape-based groups.

\subsection{Consistency Diagnosis}
\label{subsec:consistency-diagnosis}
Previous steps reveal refinement and modular relations among a flat set of specifications; \emph{consistency diagnosis} will determine whether these relations match users' intent.
To describe users' intent, an expected order should be supplied through domain knowledge or design constraints. 
The comparison exposes two kinds of mismatches.
An \emph{unexpected relation} is a proven refinement or equivalence
that conflicts with the expected order, including specifications
expected to be incomparable. 
A \emph{missing relation} is a refinement expected by the domain structure for which \tool obtains no proof.
%
Determining whether a mismatch is a specification defect requires manual validation.
\tool does not identify defects or repair the specification automatically. 

\subsection{Soundness and Completeness}
\label{subsec:theoretical-guarantees}

 
\paragraph{Soundness}
Assuming the soundness of backend SMT solvers, \tool is sound in that every reported redundancy, reuse, and module relation is semantically correct.
 
\begin{theorem}[Soundness theorem]
\label{theo:reuse}
Let $Spec_1,Spec_2\in\mathcal{X}_\sigma$.
(1) If $Spec_2$ is reachable from $Spec_1$ in the specification poset, then $Spec_1\sqsubseteq_s Spec_2$, and $c\vDash Spec_1$ implies $c\vDash Spec_2$ for every implementation $c$.
(2) If $Spec_1$ and $Spec_2$ are merged, then $Spec_1\equiv_s Spec_2$, and $c\vDash Spec_1 \iff c\vDash Spec_2$ for every $c$.
(3) If \autoref{alg:mod} returns $C_g$, then $\langle M_p\rangle\sqsubseteq_c\langle M_q\rangle$ for all nodes $p,q$ of $C_g$ such that $q$ is reachable from $p$.
\end{theorem}
 
\begin{proof}
Accepted queries are valid, and $\sqsubseteq_s$ and $\sqsubseteq_c$ are preorders.
Hence relations proved on edges extend to paths, and transitive reduction preserves reachability.
Merged specifications are mutually reachable, so they refine each other.
For implementations, let $c\vDash Spec_1$ and $\mathcal{M}\vDash pre_2$.
Since $pre_2\sqsubseteq pre_1$, we have $\mathcal{M}\vDash pre_1$, so every terminating execution $\mathcal{M}\xrightarrow{c}\mathcal{M}'$ satisfies $(\mathcal{M},\mathcal{M}')\vDash post_1$, and therefore $post_2$ because $post_1\sqsubseteq post_2$.
Thus $c\vDash Spec_2$; applying this in both directions gives (2).
For (3), \autoref{alg:mod} returns $C_g$ only if the class-order query is accepted for every edge.
\end{proof}
 
\paragraph{Completeness}
\tool is incomplete and only reports a sub-order of the ideal order: it may miss redundancy, reuse, or module components, but it never asserts a false relation.
There are two sources of incompleteness.
First, the backend SMT solver is incomplete and may reject valid queries due to the complexity or certain patterns of the formula (\autoref{sec:discuss} will show a detailed example).
Second, module recovery finds only hierarchies whose per-signature orders are isomorphic under the chosen alignment and whose edges all pass validation; methods absent from some orders are excluded. This incompleteness is acceptable, as such a dangling function derives no benefit from any inheritance relations in downstream program generation steps.

\section{Evaluation}
\label{sec:evaluation}
In this section, we evaluate the effectiveness and efficiency of \tool and answer the following research questions:

\begin{itemize}
    \item RQ1: Can \tool effectively identify redundant specifications within a set of discrete specifications?
    \item RQ2: How many refinement relations can \tool expose?
    \item RQ3: To what extent does \tool improve LLM-based code generation over the original specifications?
\end{itemize}
\subsection{Experiment Settings}
\paragraph{Benchmarks}
We construct a benchmark of \datatotal valid tasks, summarized in \autoref{tab:benchmark}. The benchmark includes \datatotalverus Verus specifications from SAFE~\cite{SAFE} and VeruSyn-algo~\cite{VeruSyn} datasets, and \datatotaldafny Dafny specifications from Vericoding~\cite{vericoding}. 
%
%
%
The original purpose of these datasets is to train LLMs to write correct Verus or Dafny specifications. They include LLM prompts, input code, and output code with verified specifications for each task. In our case, we aim to mine relations from numerous specifications without referring to the actual code. 
So, we adapt these datasets by using only the Verus and Dafny specifications as our inputs and their code as reference implementations.
From \dataold tasks, we exclude 1,650 tasks whose Verus or Dafny verifications failed and 1,196 tasks whose specifications are not in a standard format with explicit \code{requires} and \code{ensures} clauses, and construct a benchmark of \datatotal valid test cases. 


\begin{table}[t]
    \centering
    \resizebox{\columnwidth}{!}{
    \begin{tabular}{l|r|r|r r r}
        \toprule
          \multirow{2}{*}{Dataset} & \multirow{2}{*}{\#Spec} & \multirow{2}{*}{\#Valid Spec} & \multicolumn{3}{c}{Spec Lines}\\ \cmidrule(lr){4-6}
         & &  & max & min & avg\\
         \midrule
          SAFE~\cite{SAFE} & 24,828 & 24,656& 130 & 10 & 22.62 \\ 
          VeruSyn-algo~\cite{VeruSyn} & 7,396 & 4,838 & 301 & 9 & 27.75 \\
          Vericoding-dafny~\cite{vericoding} & 3,029 & 2,913 & 165 & 11 & 22.97 \\ \cmidrule(lr){1-6}
          Total & \dataold & \datatotal & 301 & 9 & 23.42 \\
         \bottomrule
    \end{tabular}
    }
    \caption{Summary of our benchmarks.}
    \label{tab:benchmark}
\end{table}

\paragraph{Experimental Setup}
\tool is implemented in Python and Rust code with Verus (0.2026.06.14.4ea7d0f) and Dafny 4.11.0. All experiments are conducted on a server running Ubuntu 22.04.5 LTS, with a 20-core Intel(R) Xeon(R) w7-2475X CPU, 256 GB of RAM, and 6 TB of disk space.

\subsection{RQ1: Effectiveness on Redundancy Identification}

In \autoref{subsec:equivalent}, we define a predicate or specification as redundant if and only if there exists another specification or predicate in the set that is logically equivalent under the $\equiv_s$ relation. 
Since the time complexity of this step is $O(n^2)$, the execution time can be hours when $n$ is large, such as \datatotal in our dataset. To speed up execution, we apply a divide-and-conquer step. Specifically, we first randomly divide the dataset into 33 chunks each containing around 1k specifications, and perform specification mining in each chunk. Then, we collect all unique dangling specifications that do not belong to any clusters and combine them with the representative specification from each cluster to form a cross-reference set. Then, we perform the specification mining again in the cross-reference set.
The divide-and-conquer step does not reduce the time complexity, but it reduces the execution time in practice. 
Intuitively, if $a$ and $b$ lie in chunks $A$ and $B$, their relation $a \equiv_s b$ can be inferred from $a \equiv_s rep(A) \equiv_s rep(B) \equiv_s b$ in the specification mining over the cross-reference set; the same holds for $ \sqsubseteq_s$, followed by transitive reduction.
Single implication checking takes 0.04s on average; a single chunk under 16-thread parallel execution takes about 18 minutes on average.
\autoref{tab:redun} shows the number of redundant specifications \tool identifies from the benchmark. Duplicate numbers in the column represent the number of specifications that are mutually equivalent. The numbers in the table represent the number of specification clusters for each size. 
Overall, \tool identifies 14.59\% (4,727 out of 32,407) redundant specifications.
%
%
Note that redundancies in \autoref{tab:redun} are common for code datasets and do not indicate the quality of the original datasets. Those original datasets are built for training LLMs, where logically equivalent specifications in different formats and with different code implementations are acceptable. 

\begin{table}[t]
    \centering
    \resizebox{\columnwidth}{!}{
    \begin{tabular}{l|cccccc|c}
        \toprule 
         \multicolumn{1}{c|}{\# Duplicates} & 2 & 3 & 4 & 5 & 6-10 & \textgreater 10 & Total \\
         \midrule
          SAFE & 845 & 255 & 137 & 69 & 99 & 12 & 
          4,202~/~24,656\\ 
          VeruSyn-algo & 142 & 34 & 11 & 4 & 0 & 0 & 
          450~/~4,838\\
          Vericoding-dafny & 20& 7& 2& 0& 1 & 0 & 75~/~2,913 \\ 
         \bottomrule
    \end{tabular}
    }
    \caption{Number of redundant specification clusters in different sizes of duplicates in the benchmark.}
    \label{tab:redun}
\end{table}

        

\subsection{RQ2: Effectiveness on Relation Mining}
\autoref{tab:relation1} reports the distribution of specification order sizes generated by \tool on the 33 benchmark chunks. Although the input specifications are originally presented as a flat collection, \tool is able to recover a substantial number of semantic relations among them. Overall, \tool constructs 961 non-trivial orders, grouping 7.94\% (2572 out of \datatotal) specifications into orders with at least two nodes. This result suggests that even algorithm-oriented benchmarks, such as sorting, searching, and list-processing tasks, contain considerable latent structure that is not explicit in the original benchmark organization.
In total, 638 orders contain two specification nodes and 183 orders contain three nodes. This is expected because many benchmark specifications are designed for independent programming tasks and therefore only admit local refinement. 
Beyond these small cases, \tool identifies 140 orders with at least four nodes, including 43 orders with more than five nodes. These larger orders indicate that some benchmarks contain richer refinement structures, where they can be organized into a shared hierarchy.

\begin{table}[t]
    \centering
    \resizebox{\columnwidth}{!}{
    \begin{tabular}{l|c|c|cccccc}
        \toprule
         \multirow{2}{*}{Dataset} & \multirow{2}{*}{\#Spec Order} & \multirow{2}{*}{\#Spec} & \multicolumn{6}{c}{\#Spec Nodes per order} \\ \cmidrule(lr){4-9}
         & & & 2 & 3 & 4 & 5 & 6-10 & \textgreater 10 \\ 
         \midrule
         SAFE & 717 & 1934 & 477 & 127 & 50 & 29 & 31 & 3\\
         VeruSyn-algo & 230 & 597 & 153 & 52 & 10 & 7 & 7 & 1\\
         Vericoding-dafny & 14 & 41 & 8 & 4 & 0 & 1 & 1 & 0\\
         \midrule 
         Total & 961 & 2572 & 638 & 183 & 60 & 37 & 39 & 4 \\
         
         \bottomrule
    \end{tabular}
    }
    \caption{Statistics of generated specification orders from \tool on the benchmark.}
    \label{tab:relation1}
\end{table}

\subsection{RQ3: Effectiveness on Code Generation}
\label{subsec:rq3}

We first build three lightweight downstream specification-based code generation agents:

\subsubsection{baseline} The agent takes each individual specification and generates the code with a maximum of $n$ attempts.
\subsubsection{relation-aware} The agent takes one order cluster mined by \tool with all the specifications and generates code for all specifications at one time with $n$ attempts.
\subsubsection{\tool} For each order cluster, the agent a) takes the bottom specifications; b) generates code; c) if the generated code passes Verus's or Dafny's verification, it will be directly reused for the specifications in upper positions of the specification order; d) if the generated code fails verification in $n$ attempts, it gets the next upper specification and repeats steps b) - d) till functions in the whole order are generated.

We set $n$ to 5 and compare the performance of three agents in the benchmark under three LLMs: GPT-5.5, Claude Haiku 4.5, and Qwen3.8-flash.
\autoref{tab:downstream} reports the results. Success@1 is the fraction of tasks solved on the first attempt, and Success@5 is the fraction solved within five iterations. Avg. tokens is the total number of input and output tokens consumed per
task, averaged over all tasks, both successful and failed. Reused tasks are tasks that \tool solves entirely through code reuse, without any LLM call, which applies only to the \tool setting agent. Avg.\ reused LoC is the average number of reused lines of code per reused task.

We observe that the \emph{relation-aware} setting reduces token consumption because the agent can process related specifications together. However, simply providing the refinement relation as extra prompt context does not consistently improve the success rate. This suggests that the refinement relation is useful, but asking the LLM to reason over an entire order at once may also introduce additional complexity.
\emph{\tool} reduces average token consumption because it safely reuses verified code from stronger specifications for more general specifications in the order without the need to ask LLMs for those tasks. 
The arithmetic mean of the code-reuse rates across the nine settings is approximately 20.94\%.
Overall, \tool outperforms the baseline on most of the benchmarks with a high success rate and avoiding repeated generation for a non-trivial portion of tasks. The average reused LoC reveals how each model writes the code. A one-liner and a long loop implementation can both satisfy the same specification, so the same dataset yields different reused LoC averages. We observe that this model-writing style is preserved across datasets.


\begin{table*}[t]
    \centering
    \resizebox{\textwidth}{!}{
    \begin{tabular}{l|c|c|c|ccccc}
        \toprule
        Dataset & Total & Model & Setting  & Success@1& Success@5 & Avg. Tokens & Reused Tasks & Avg. Reused LoC\\
        \midrule 
         \multirow{9}{*}{SAFE} & \multirow{9}{*}{506} & \multirow{3}{*}{GPT-5.5} & Baseline  & 301 (59.49\%) & 336 (66.40\%) & 4929.10 & - & - \\
          & & & Relation-aware  & 230 (45.45\%) & 326 (64.43\%) & 3745.16 & - & - \\ 
          & & & \tool  & 301 (59.49\%)& 340 (67.19\%) & 4729.23 & 82 (16.21\%)& 17.24 \\ \cline{3-9}
          & & \multirow{3}{*}{Claude Haiku 4.5} & Baseline & 96 (18.97\%) & 110 (21.74\%) & 6017.90 & - & - \\ 
          & & & Relation-aware & 104 (20.55\%) & 115 (22.73\%) & 806.54 & - & - \\ 
          & & & \tool & 124 (24.51\%) & 134 (26.48\%) & 5625.73 & 45 (8.89\%) & 5.24\\ \cline{3-9}
          & & \multirow{3}{*}{Qwen3.8-flash} & Baseline & 206 (40.71\%) & 212 (41.90\%) & 3586.58 & - & - \\ 
          & & & Relation-aware & 138 (27.27\%) & 142 (28.06\%) & 1522.95 & - & -\\ 
          & & & \tool & 209 (41.30\%)& 212 (41.90\%)& 1509.52 & 56 (11.07\%) & 3.16\\
          \midrule
         \multirow{9}{*}{VeruSyn-algo} & \multirow{9}{*}{266} & \multirow{3}{*}{GPT-5.5} & Baseline & 223 (83.83\%) & 244 (91.73\%) & 3155.75 & - & - \\
          & & & Relation-aware  & 205 (77.07\%)& 247 (92.86\%) & 2162.07 & - & - \\
          & & & \tool  & 230 (86.47\%) & 247 (92.86\%) & 1919.35 & 110 (41.35\%) & 21.08 \\ \cline{3-9}
          
          & & \multirow{3}{*}{Claude Haiku 4.5} & Baseline & 85  (31.95\%) & 153 (57.52\%) & 3872.41 & - & - \\ 
          & & & Relation-aware & 104  (39.10\%) & 150  (56.39\%) & 2283.79 & - & - \\ 
          & & & \tool &  100 (37.59\%)& 178  (66.92\%)  & 2352.07 & 33 (12.41\%) & 8.09 \\ \cline{3-9}
          & & \multirow{3}{*}{Qwen3.8-flash} & Baseline & 118 (44.36\%) & 119 (44.74\%) & 1890.77 & - & - \\ 
          & & & Relation-aware & 100 (37.59\%) & 100 (37.59\%) & 1076.45 & - & - \\ 
          & & & \tool & 123 (46.24\%) & 125 (46.99\%) & 1146.41 & 48 (18.05\%) & 1.98\\
          \midrule
          \multirow{9}{*}{Vericoding} & \multirow{9}{*}{41} & \multirow{3}{*}{GPT-5.5} & Baseline & 40 (97.56\%) & 41 (100.00\%) & 855.98 & - & - \\
          & & & Relation-aware & 40 (97.56\%) & 41 (100.00\%) & 962.71 & - & -\\ 
          & & & \tool & 40 (97.56\%) & 40 (97.56\%) & 660.80 & 15 (36.59\%) & 5.27\\ 
          \cline{3-9}
          & & \multirow{3}{*}{Claude Haiku 4.5} & Baseline & 23 (56.10\%) & 26 (63.41\%) & 3559.73 & - & -\\ 
          & & & Relation-aware & 15 (36.59\%) & 20 (48.78\%) & 574.71 & - & - \\ 
          & & & \tool & 24 (58.54\%) & 27 (65.85\%) & 2991.88 & 8 (19.51\%) & 3.00\\ \cline{3-9}
          & & \multirow{3}{*}{Qwen3.8-flash} & Baseline & 31 (75.61\%) & 32 (78.05\%) & 1597.27 & - & - \\ 
          & & & Relation-aware & 24 (58.54\%) & 24 (58.54\%) & 1665.10 & - & - \\ 
          & & & \tool & 32 (78.05\%) & 33 (80.49\%) & 1277.39 & 10 (24.39\%) & 3.00\\
         \bottomrule
    \end{tabular}
    }
    \caption{Performance of \tool in improving downstream code generation agents.}
    \label{tab:downstream}
\end{table*}

\section{Case Study}
\label{sec:case_study}
\begin{figure}[t]
    \centering
    \input{chapters/code/casestudy1}
    \caption{An example set of specifications from VeruSyn-algo. }
    \label{fig:case1-code}
\end{figure}

\begin{figure}[t]
    \centering
    \includegraphics[width=1\linewidth]{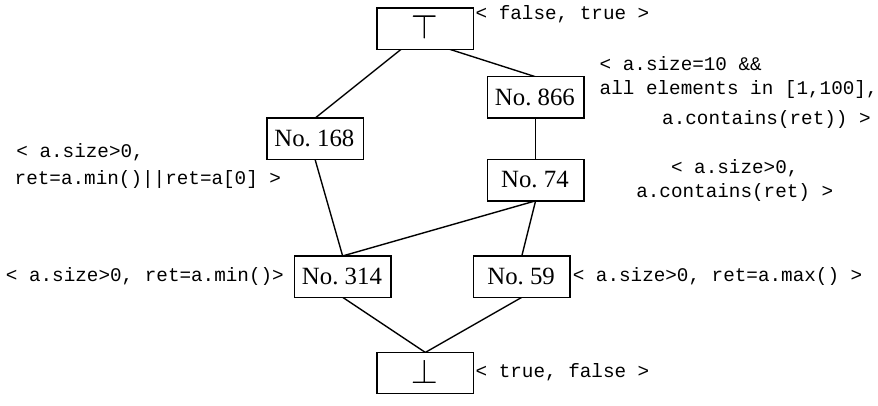}
    \caption{The lattice built from specifications in \autoref{fig:case1-code}.}
    \label{fig:case1-lat}
\end{figure}

\noindent\textbf{Code Reusing.}
\autoref{fig:case1-code} presents the specifications of a five-spec-node cluster identified in the relation mining step with the lattice shown in \autoref{fig:case1-lat}, where summarized specifications are next to the nodes. 
Specifically, No.74 test case returns an arbitrary value from a non-empty array; No.314 and No.59 return the minimum and maximum value from a non-empty array, respectively; No.168 returns either the first element or the minimum value; and No.866 returns an element but with a stronger precondition on the array elements. 
Except for the top and bottom nodes, every node can directly reuse the implementation from the downward nodes. 
For example, the code for spec No.314 can be borrowed to implement spec No.74, since $ret = a.min() \Rightarrow a.contains(ret)$. 
In this case, with the implementation of No.314 and No.59, \tool can get the implementation of all other nodes in the lattice for free. 
The reuse relation captures functional correctness with respect to the stated specifications, but it does not account for properties that the specifications omit, such as efficiency. 
Reusing an implementation that satisfies a stronger functional specification is sound with respect to the weaker specification, but it need not preserve desirable unstated qualities.
When efficiency is part of the requirement, it should be represented in the specification. 
Adding that requirement changes the specification and may invalidate the previously inferred refinement relation; reuse is then permitted only if the new relation is established. 

\noindent\textbf{Consistency Diagnosis.}
\label{subsec:case-study-false-positive}
In our benchmarks, intended behavior is primarily described in natural language rather than encoded as a formal reference order. 
We therefore conducted an exploratory screening of 321 recovered specification orders, randomly sampled from the 961 output specification orders. 
For each order, GPT-5.5 was provided with the specification orders, the available task description, and, for specification-generation tasks, the corresponding code. 
It flagged 148 orders as potentially inconsistent. We manually reviewed all 148 flagged orders against the available descriptions and code. 
Of these, nine appeared to place a node too high in the order, six too low, and 73 involved mixed issues or specification content that could not be explained by a single positional adjustment. 
The remaining 60 orders appeared consistent with the available descriptions and code. 
In our diagrams, higher nodes represent weaker specifications and lower nodes represent stronger specifications. 
These results describe candidates and patterns identified through exploratory screening; they do not measure automatic defect-detection precision or recall, since we did not manually assess the unflagged orders or establish a formal reference order.
We illustrate the following two examples:

\begin{lstlisting}[style=verus,escapechar=`]
/--- spec_post_255 ---/
spec fn list_positive(list:&Vec<i32>,result:bool)->bool{
    result == true ==> forall |i: int| 0 <= i < list@.len() ==> list@[i] > 0 &&
    result == false ==> exists |i: int| 0 <= i < list@.len() && list@[i] <= 0
}
/--- spec_post_258 ---/
spec fn list_sorted(vec:&Vec<i32>,result:bool)->bool{
    result ==> forall |i: int| 0 <= i < vec@.len() - 1 ==> #[trigger] vec@[i] <= vec@[i + 1] &&
    !result ==> exists |i: int| 0 <= i < vec@.len() - 1 && #[trigger] vec@[i] > vec@[i + 1]
}
\end{lstlisting}

At first glance, \texttt{spec\_post\_255} appears to specify that
\texttt{result} is true exactly when all elements in the vector are positive.
Similarly, \texttt{spec\_post\_258} appears to specify that \texttt{result} is
true exactly when the vector is sorted in non-decreasing order. 
Under this intended interpretation, the refinement relation should not hold.
However, \tool identifies the refinement relationship. 
The reason is that both generated postconditions are parsed as tautologies.
Because the body of a quantifier extends to the end of the expression
and \texttt{\&\&} binds tighter than \texttt{==>}, the expression is
parsed more like:

\begin{lstlisting}[style=verus,escapechar=`]
(result == true) ==> forall |i: int|
    0 <= i < list@.len() ==> (
        (list@[i] > 0 && result == false) ==> exists |i: int| ...
    )
\end{lstlisting}

This formula is always true. If \texttt{result} is false, the outer implication
is vacuous. If \texttt{result} is true, then the inner conjunct
\texttt{result == false} is false, making the inner implication vacuously true.
Therefore, \texttt{spec\_post\_255} holds for every input. 
This case study shows that syntactic ambiguity in generated specifications can
make semantically unrelated specifications appear related. 
The problem is not caused by Verus, but
by malformed generated specifications whose intended conjunction structure is lost during parsing.
\section{Discussion and Limitations}
\label{sec:discuss}

\noindent\textbf{Transportability.}
The core idea of \tool is not tied to any particular programming language, verifier, or target toolchain. 
The central abstraction of \tool is to organize specifications according to refinement-aware relations, such as implication, strengthening, and weakening. 
These relations can be instantiated in different formal environments. 

\noindent\textbf{Limitations.}
\tool builds on the trust of the underlying SMT solver. 
When the solver fails to discharge a valid implication, \tool reports a spurious bug rather than a real defect. 
\autoref{fig:smterror} illustrates one such case from our dataset. 
The three postconditions are logically equivalent, yet Verus rejects the verification of $spec\_post\_682 \Rightarrow spec\_post\_153$ because the quantifier trigger \code{array@[i-1]} contains arithmetic that the solver cannot e-match against the available ground terms. 
The resulting failure is a solver artifact, not evidence of a flaw in the specification. 
Because such false positives are possible, we present bug finding as a theoretical capability of \tool and leave it out of our large-scale evaluation. 
Besides, system-level specifications are an ideal source for evaluating \tool with stronger underlying relations, but no dataset is immediately available. Existing datasets, such as VeruSAGE~\cite{VeruSAGE} and VeruSyn-sys~\cite{VeruSyn}, are designed for specification generation. 
Reusing them requires extra static code analysis to extract formatted system-level specifications. 
We defer them to future work.
\begin{figure}
    \centering
    \input{chapters/code/smtError}
    \caption{An example of SMT-related false positive in \tool. Verification of $spec\_post\_682 \Rightarrow spec\_post\_153$ fails.}
    \label{fig:smterror}
\end{figure}

\section{Related Work}

\noindent\textbf{Formal Specification Generation.}
A line of work studies natural-language-to-specification translation~\cite{beg2025shortsurveyformalisingsoftware}. 
For example, \textsc{nl2postcond} investigates whether LLMs can translate informal natural-language intent into executable postconditions and evaluates the generated specifications by correctness and bug-discriminating power~\cite{endres2024can}. 
Subsequent work extends this direction from postconditions to full functional contracts, showing that missing input assumptions can lead to false alarms during verification~\cite{richter2025postconditionslargelanguagemodels}. 
Other studies target verification languages and modeling formalisms such as Dafny~\cite{leino2010dafny} and TLA+~\cite{lamport1999specifying}, showing that LLMs can sometimes produce syntactically valid specifications but still struggle to generate semantically correct specifications without expert oversight~\cite{misu2024towards,spencer2026tla,bisharat2026can,11334568}.
%
\textsc{AutoSpec} synthesizes specifications for automated program verification by combining LLM generation with static analysis, program decomposition, and verifier-based validation~\cite{wen2024enchanting}.
\textsc{SpecGen} uses LLMs to synthesize formal program specifications from source programs and combines LLM generation with mutation-based repair and verifier feedback~\cite{ma2025specgen}. 
These approaches are complementary to ours: they focus on producing specifications from a particular program source, whereas our method treats the initial specification as an input artifact and then incrementally improves its quality.

\noindent\textbf{Program Verification Benchmarks.}
The need for specification reorganization is also visible in recent verified-code-generation benchmarks.
\textsc{VERINA} introduces a benchmark for verifiable code generation that supports a modular evaluation of code generation, specification generation, proof generation, and their compositions~\cite{ye2026verina}.
\textsc{CLEVER} evaluates end-to-end verified code generation in Lean, where each problem requires generating a formal specification that matches a held-out ground-truth specification and generating an implementation that provably satisfies it~\cite{thakur2026clever}.
SAFE targets automated proof generation for Rust code in Verus and uses a self-evolving cycle of data synthesis, fine-tuning, verifier feedback, and self-debugging~\cite{SAFE}.
VeruSyn scales this direction by synthesizing a large corpus of Verus programs, each paired with a formal specification and proof, to reduce the cost of proof synthesis on Rust systems~\cite{VeruSyn}.
Our work is complementary: we focus on reorganizing, refining, and strengthening the specification before it is used as a verification target.

\noindent\textbf{Formal Concept Analysis.}
Formal Concept Analysis (FCA) provides a mathematical framework for organizing objects and their shared attributes into concept hierarchies~\cite{Tilley2005}.
Wille's work establishes FCA as a mathematical theory of concepts and concept hierarchies~\cite{wille2005formal,wille2009restructuring}, while conceptual exploration further studies how concept lattices and attribute implications can be incrementally constructed and refined through interaction with domain knowledge~\cite{ganter2016conceptual}.
FCA has also been applied to software engineering.
Tilley et al. survey FCA support for software engineering activities, including software maintenance, object-oriented class identification, and agile methods~\cite{Tilley2005}.
Our work applies to formal specifications and is further extended with a refinement relationship.

\section{Conclusion}
\label{sec:conclusion}

This paper presented \tool{}, a refinement-aware framework for
reorganizing LLM-generated Hoare-style specifications. 
By constructing refinement orders, \tool{} can identify semantically redundant specifications, expose opportunities for code reuse, and surface suspicious structures. 
It provides a principled middle layer between LLM-generated specifications and downstream tasks, helping turn a flat and noisy specification pool into an auditable structure for trustworthy development.

\bibliographystyle{IEEEtran}
\bibliography{ref}

\end{document}